\documentclass[journal]{IEEEtran}
\usepackage{cite}
\usepackage{amsmath,amssymb,amsfonts}
\usepackage[caption=false,font=footnotesize]{subfig}
\usepackage{graphicx}
\usepackage{amsthm}
\newtheorem{proposition}{Proposition}

\graphicspath{{./images/}}
\DeclareGraphicsExtensions{.pdf,.jpeg,.png}
\usepackage{textcomp}
\usepackage{xcolor}

\newcounter{tempEquationCounter}
\newcounter{thisEquationNumber}
\makeatletter
\newcommand\fs@spaceruled{\def\@fs@cfont{\bfseries}\let\@fs@capt\floatc@ruled
  \def\@fs@pre{\vspace{0.5\baselineskip}\hrule height.8pt depth0pt \kern2pt}%
  \def\@fs@post{\kern2pt\hrule\relax}%
  \def\@fs@mid{\kern2pt\hrule\kern2pt}%
  \let\@fs@iftopcapt\iftrue}
\makeatother

\makeatletter
\newcommand{\tablecaption}{\def\@captype{table}\caption}
\makeatother

\begin{document}

\title{Joint PAPR Reduction and Physical-Layer Security Enhancement for AFDM}

\author{Hengxuan Liu, Vincent Savaux, and Arman Farhang%
\thanks{Hengxuan Liu and Arman Farhang are with the Department
of Electronic and Electrical Engineering, Trinity College Dublin,
Ireland (email: \{liuh6, arman.farhang\}@tcd.ie).}%
\thanks{Vincent Savaux is with b\textless{}\textgreater{}com, Cesson-Sévigné,
France (email: vincent.savaux@b-com.com).}%
\vspace{-0.5cm}
}

\maketitle

\begin{abstract}
In this letter, we propose a nonlinear pre-chirp phase function for affine frequency division multiplexing (AFDM) that provides physical-layer security (PLS) while simultaneously reducing the peak-to-average power ratio (PAPR), whereas the existing AFDM literature focuses on PAPR reduction and PLS separately. Our proposed phase function has two parameters: a security-sensitive parameter for PLS and an auxiliary parameter for PAPR reduction based on a candidate-based selected mapping approach. Our design suppresses the pronounced correlation peaks observed between candidate signals generated using different chirp parameters in existing PAPR reduction methods. Numerical results demonstrate resilience to the evaluated finite-grid exhaustive-search attacks and PAPR performance close to the theoretical lower bound, with gains over existing methods reported in the literature. 

\end{abstract}

\begin{IEEEkeywords}
Affine frequency division multiplexing, physical layer security, peak-to-average power ratio, selected mapping, cross-candidate correlation.
\end{IEEEkeywords}

\vspace{-0.3cm}
\section{Introduction}

Affine frequency division multiplexing (AFDM) is an emerging multicarrier modulation scheme based on the quadratic-phase discrete affine Fourier transform (DAFT) that provides a full delay-Doppler representation of the wireless channel \cite{AFDM}. By placing data symbols on orthogonal chirp subcarriers, AFDM spreads each symbol across the entire time-frequency plane and exploits the full channel diversity \cite{AFDM}. This enables AFDM to achieve robustness against doubly selective channels, making it a promising alternative to orthogonal frequency-division multiplexing (OFDM) for future wireless networks \cite{6G1,6G2}. 

AFDM is characterized by two adjustable chirp parameters: the pre-chirp and post-chirp parameters. The post-chirp parameter is specifically adjusted to cope with the Doppler effect and is crucial for achieving full diversity \cite{AFDM}. The pre-chirp parameter is typically exploited for other purposes, such as peak-to-average power ratio (PAPR) reduction and physical layer security (PLS) \cite{c2_PAPR1,c2_PAPR2,GPS,CSM,c_2hopping,c2change}. For PAPR reduction, two representative methods are grouped pre-chirp selection (GPS) \cite{GPS} and chirp parameter selected mapping (CSM) \cite{CSM}. GPS reduces the PAPR by assigning different pre-chirp parameters to groups of subcarriers and searching for the combination that yields the lowest PAPR. This is while CSM adopts a simpler structure by selecting the best candidate from a set of pre-chirp parameters. Both methods are effective and CSM can closely approach the theoretical lower bound of the PAPR complementary cumulative distribution function (CCDF) with suitable candidate designs \cite{CSM}. However, these methods are not designed to provide PLS.

To enhance PLS, in \cite{c_2hopping}, the pre-chirp parameters are selected from a pre-designed codebook, which increases the parameter-search space at the eavesdropper. However, the resulting security enhancement is not explicitly controlled through the waveform design. In \cite{c2change}, a secure AFDM scheme is proposed in which a set of pre-chirp parameters is derived from the reciprocal channel between legitimate users. Although both approaches improve the security of AFDM, they primarily exploit the pre-chirp parameter itself as the security-enabling quantity and not jointly for PAPR reduction and security. This creates a potential conflict with PAPR-reduction schemes such as GPS and CSM, which also rely on modifying or selecting the same pre-chirp parameter. 

Hence, to address the above-mentioned research gaps, in this letter, we propose a new non-linear pre-chirp parameter structure that can simultaneously enhance PLS and reduce the PAPR without increasing the complexity of CSM. Given its strong PAPR-reduction performance and simple candidate-selection structure, CSM is adopted as the main benchmark for our proposed scheme. In the proposed structure, the security-sensitive pre-chirp parameter is preserved while an additional phase-function parameter is used for PAPR-oriented candidate selection. We also conduct a correlation analysis, which shows that the nonlinear phase term alleviates the cross-candidate correlation peaks inherent to the CSM method in \cite{CSM}. These peaks cause PAPR performance to degrade as the spacing between candidate values and the number of candidates increases. By reducing correlation peaks, our method mitigates this limitation of CSM. Simulation results show that our proposed technique achieves up to 4~dB and 2~dB PAPR reduction over conventional AFDM and CSM-based AFDM, respectively, while simultaneously providing PLS capability.

The rest of the paper is organized as follows. Section~II reviews the AFDM signal model and introduces the PAPR metric. Section~III introduces the proposed nonlinear phase function, shows how the proposed function is combined with CSM, discusses its security advantage and analyzes its complexity. Section IV presents the cross-candidate correlation analysis. Simulation results are presented in Section~V and finally, Section~VI concludes the paper.

\vspace{-0.3cm}
\section{System Model}
AFDM employs the inverse DAFT (IDAFT) to map constellation symbols from the affine domain to the time domain, using chirp subcarriers as orthogonal basis functions~\cite{AFDM}. Considering $N$ chirp subcarriers, the modulated signal in time domain can be expressed as
\vspace{-0.1cm}
\begin{equation}
s[n] = \sum_{m=0}^{N-1} x_m q_m[n], 
\quad n = 0, \ldots, N-1,
\label{eq:afdm_signal}
\end{equation}
\vspace{-0.1cm}
where $x_m$ denotes the $m^{\rm th}$ transmit data symbol and $q_m[n]= \frac{1}{\sqrt{N}}e^{j2\pi\bigl(c_1 n^2 + c_2 m^2 + \frac{nm}{N}\bigr)}$ is the transmitter basis function corresponding to the $m^{\rm th}$ chirp subcarrier.
The parameters $c_1,c_2\in\mathbb{R}$ are AFDM chirp parameters. 
By stacking the signal and data samples into vectors $\mathbf{s}=[s[0],\ldots,s[N-1]]^{\rm T}$ and $\mathbf{x}=[x_0,\ldots,x_{N-1}]^{\rm T}$, respectively, \eqref{eq:afdm_signal} can be written in matrix form as $\mathbf{s} = \mathbf{Q}\mathbf{x}$,
where 
$\mathbf{Q} = \mathbf{\Lambda}_{c_1}^{\mathrm H} \mathbf{F}_N^{\mathrm H} \mathbf{\Lambda}_{c_2}^{\mathrm H}$ %
is the unitary AFDM modulation matrix, with
$
\mathbf{\Lambda}_{c}
=
\operatorname{diag}
\big(
[1,
e^{-j2\pi c},
\ldots,
e^{-j2\pi c\,(N-1)^2}]^{\rm T}
\big),
$ $c \in \{c_1,c_2\}$, 
and $\mathbf{F}_N$ denoting the normalized $N$-point discrete Fourier transform (DFT) matrix with the elements $[\mathbf{F}_N]_{p,q}=\frac{1}{\sqrt{N}}e^{\frac{-j2\pi pq}{N}}$ for $p,q=0,\ldots,N-1$.

To cope with the delay spread of the multipath channel and avoid inter symbol interference, a chirp-periodic prefix (CPP) is appended at the beginning of each AFDM symbol. If the maximum delay shift of the channel is $l_{\max}$, the CPP length $L$ should be larger than $l_{\max}-1$. Therefore, the CPP is defined as
$s[n] = s[N+n] e^{-j2\pi c_1 \bigl(N^2 + 2Nn\bigr)}$, $n=-L,\ldots,-1$.

After appending CPP, the transmit signal propagates through a doubly dispersive channel. At the receiver side, the received discrete-time signal after CPP removal can be expressed as
\vspace{-0.1cm}
\begin{equation}
\mathbf{r} = \mathbf{H}\mathbf{s} + \mathbf{w},
\label{eq_receive_signal}
\end{equation}
\vspace{-0.1cm}
where $\mathbf{w}$ denotes the complex additive white Gaussian noise vector with  the variance of $\sigma_w^2$, i.e., $\mathbf{w}\sim \mathcal{CN}(\mathbf{0},\sigma_w^2 \mathbf{I}_N)$. The channel matrix $\mathbf{H}$ is represented as
$\mathbf{H} = \sum_{p=0}^{P-1} h_p \, {{\mathbf\Gamma}_{\mathrm{cpp},p}} \, \boldsymbol{\Pi}^{l_p} \, \boldsymbol{\Delta}^{\nu_p}$,
where $h_p$, $l_p\in [0,l_{P-1}]$ and $\nu_p \in [-\nu_{\max}, \nu_{\max}]$ denote the complex channel coefficient, delay and Doppler shift for path $p$, respectively. $P$ is the total number of paths, $l_{\max}=l_{P-1}$ and $\nu_{\max}$ are the maximum delay and Doppler shift of the channel, respectively. $\mathbf{{\Pi}}$ is the forward cyclic-shift matrix and $
\mathbf{{\Delta}} =
\operatorname{diag}
\bigl([1,
e^{-j \frac{2\pi}{N}},
...,
e^{-j  \frac{2\pi}{N}(N-1)}]^{\rm T}
\bigr)
$ is the unit Doppler shift matrix. 
The matrix $\boldsymbol{\Gamma}_{\mathrm{cpp},p}\in \mathbb{C}^{N\times N}$ models the effect of the CPP which is given by
\vspace{-0.1cm}
\begin{equation}
\boldsymbol{\Gamma}_{\mathrm{cpp},p}
\!=\!
\operatorname{diag}(\!
\begin{cases}
\!e^{-j2\pi c_1 \!(N^2 \!-\! 2N(l_p-n))}\!, \!\!\!\!\!& n\!<\!l_p \\
\!1, & n\!\ge\! l_p
\end{cases}
\!\!, n\!=\!0,\ldots,N-1).
\label{gamacpp}
\end{equation}
\vspace{-0.1cm}

The received signal in (\ref{eq_receive_signal}) is demodulated and transformed into the affine domain by applying the DAFT operation as
\vspace{-0.1cm}
\begin{equation}
\begin{aligned}
\mathbf{y}
&= \mathbf{Q}^{\rm H}\mathbf{r} \\
&= \mathbf{\Lambda}_{c_{2}}
\mathbf{F}_N
\mathbf{\Lambda}_{c_{1}}
\mathbf{H}
\mathbf{\Lambda}_{c_{1}}^{\rm H}
\mathbf{F}_N^{\rm H}
\mathbf{\Lambda}_{c_{2}}^{\rm H}
\mathbf{x}
+ \widetilde{\mathbf{w}} \\
&= \mathbf{H}_{\rm eff}\mathbf{x} + \widetilde{\mathbf{w}},
\end{aligned}
\end{equation}
\vspace{-0.1cm}
where
$
\mathbf{H}_{\rm eff}
=
\mathbf{\Lambda}_{c_{2}}
\mathbf{F}_N
\mathbf{\Lambda}_{c_{1}}
\mathbf{H}
\mathbf{\Lambda}_{c_{1}}^{\rm H}
\mathbf{F}_N^{\rm H}
\mathbf{\Lambda}_{c_{2}}^{\rm H}
$
and $\widetilde{\mathbf{w}} = \mathbf{Q}^{\rm H}\mathbf{w}.$ Since $\mathbf{Q}$ is unitary, $\widetilde{\mathbf{w}}$ has the same covariance as $\mathbf{w}$.

For equalization, we consider the minimum mean square error (MMSE) equalizer, given by
$\widehat{\mathbf{x}} = \mathbf{G}_{\rm MMSE}\mathbf{y}$,
where
$\mathbf{G}_{\rm MMSE} = \bigl( \mathbf{H}_{\rm eff}^{\rm H}\mathbf{H}_{\rm eff} + \sigma_w^2 \mathbf{I}_{N} \bigr)^{-1} \mathbf{H}_{\rm eff}^{\rm H}$.

\vspace{-0.2cm}
 \subsection{PAPR of AFDM}

 PAPR is defined as the ratio of the peak power to the average power of the transmit signal, i.e., 
${\rm PAPR}(\mathbf{s}) = \frac{\underset{0\leq n \leq N-1}{\rm max} |s[n]|^2}{\mathbb{E}\{|s[n]|^2\}}$. %

The statistical behavior of the PAPR is commonly characterized by its complementary cumulative distribution function (CCDF), which is defined as
$F_{\rm PAPR}(\gamma)\!=\!{\rm Pr} \{{{\rm PAPR}(\mathbf{s})}\geq \gamma \}$. %

According to the central limit theorem (CLT), when $N$ is sufficiently large, the real and imaginary parts of $s[n]$ can be approximated as independent Gaussian random variables. Therefore, $|s[n]|$ approximately follows a Rayleigh distribution.
Assuming that the time-domain samples are mutually independent and that the average signal power is normalized to one, the CCDF of the PAPR can be expressed as $F_{\mathrm{PAPR}}(\gamma)= \Pr\left\{\max_{0\leq n\leq N-1}|s[n]|^2 \geq \gamma\right\}= 1-\bigl(1-e^{-\gamma}\bigr)^N$ \cite{CCDF_limit}.
\vspace{-0.2cm}
\subsection{Security Scenario}

We consider a scenario in which a malicious eavesdropper attempts to intercept the communication between the base station and the legitimate user equipment. We assume a worst-case scenario in which the eavesdropper is perfectly synchronized and has perfect knowledge of the channel matrix $\mathbf{H}$ as well as the transmitted pilot sequence $\mathbf{x}$. The only unknown parameter is the chirp parameter $c_2$, which determines the demodulation matrix $\mathbf{Q}$. The eavesdropper then attempts to recover the unknown chirp parameter through an exhaustive-search procedure.

\vspace{-0.3cm}
\section{Proposed Phase Function design}
In this section, we propose a nonlinear phase function for the pre-chirp parameter $c_2$. This function ensures security and it can simultaneously be combined with CSM to effectively reduce PAPR. Furthermore, it introduces no additional complexity compared to the conventional CSM method in \cite{CSM}.
\vspace{-0.2cm}
\subsection{Proposed Phase Function}
Substituting the term $c_2m^2$ with a general function $f(c_2,m;\kappa)$ in the transmitter basis function, $q_m[n]$, in \eqref{eq:afdm_signal}, the transmit signal can be expressed as
\vspace{-0.1cm}
\begin{equation}
s[n] =
\frac{1}{\sqrt{N}}
\sum_{m=0}^{N-1}
x_m
e^{
j2\pi
\bigl(
c_1 n^2 + \frac{mn}{N} + f(c_2,m;\kappa)
\bigr)
}.
\label{eq_general_modulation}
\end{equation}
\vspace{-0.1cm}
Building on the security-oriented phase function proposed in \cite{PLS}, we consider
\vspace{-0.1cm}
\begin{equation}
f(c_2,m;\kappa)=\kappa m^2 \cos\!\big(\pi c_2 m^b\big),
\label{eq_phase_function}
\end{equation}
\vspace{-0.1cm}
where $\kappa\in\mathbb{R}$, $b\in\mathbb{Z}$, and $b>0$.
While this phase structure was originally designed to enhance the robustness of AFDM against brute-force demodulation, here we further exploit the additional degree of freedom $\kappa$ to generate CSM candidates for PAPR reduction. 
The proposed phase function remains closely related to conventional AFDM, since the quadratic term $m^2$ is preserved and the additional cosine factor is bounded as $\left|\cos(\pi c_2 m^b)\right|\leq 1$. 

\vspace{-0.2cm}

\subsection{Security Analysis}

The robustness of AFDM against brute-force demodulation can be characterized by the exhaustive-search complexity with respect to $c_2$ at the eavesdropper. As established in \cite{PLS}, this complexity is governed by the sensitivity of the phase function to $c_2$. Specifically, for a fixed phase mismatch between the true phase function and its estimate, the search complexity scales as $\eta \propto \max_{0\leq m\leq N-1}\left|\frac{\partial f(c_2,m;\kappa)}{\partial c_2}\right|$. 

For conventional AFDM, $\max_{0\leq m\leq N-1}
\left|
\frac{\partial f(c_2,m;\kappa)}{\partial c_2}
\right|
= (N-1)^2.$
Therefore, the exhaustive-search complexity for an eavesdropper to estimate $c_2$ scales as $\mathcal{O}(N^2)$. For the proposed structure, the phase sensitivity is given by $\left|
\frac{\partial f(c_2,m;\kappa)}{\partial c_2}
\right|
=
\left|
\kappa\pi m^{2+b}
\sin\bigl(\pi c_2 m^b\bigr)
\right|.$
For operating points where $\left|\sin\bigl(\pi c_2 m^b\bigr)\right| \neq 0$, the maximum phase sensitivity scales as $\mathcal{O}(N^{2+b})$. Consequently, the exhaustive-search complexity with respect to $c_2$ also scales as $\mathcal{O}(N^{2+b})$, representing an approximately $N^b$-fold increase over conventional AFDM. Since $b$ can be increased subject to practical implementation constraints, the proposed structure provides a controllable increase in the search complexity faced by an eavesdropper, thereby enhancing the physical layer security of AFDM.
\vspace{-0.2cm}

\subsection{Combining with CSM}
In this subsection, we show how our proposed phase function in \eqref{eq_phase_function} can be combined with the CSM technique in \cite{CSM}.
Let $\mathcal{K}=\{\kappa_{0}, \ldots, \kappa_{U-1}\}$, where $U$ denotes the number of candidates. For the $u$th candidate, we define $\mathbf{\Lambda}_{\kappa_u}
= \operatorname{diag}\big
([1,
e^{-j2\pi \kappa_u \!\cos(\pi c_2)},
\ldots, e^{-j2\pi \kappa_u \!(N-1)^2 \!\cos(\pi c_2 (N\!-\!1)^b)}]^{\rm T}
\big).$
For the data vector $\mathbf{x}$, the time-domain signal corresponding to each $\kappa_u$ is
$\mathbf{s}_{u}\!\!=\!\!\mathbf{\Lambda}_{c_{1}}^{\mathrm H}\mathbf{F}_N^{\mathrm H}\mathbf{\Lambda}_{\kappa_{u}}^{\mathrm H}\mathbf{x}$, $u\!=\!0,\ldots,U-1$.

We choose the candidate $\mathbf{s}_u$ with the smallest PAPR for $\mathbf{x}$. In conventional CSM, the transmitter needs to convey the selected $c_2$ value to the receiver \cite{CSM}. This conflicts with the use of $c_2$ as a secret waveform parameter for physical layer security. In the proposed structure, however, PAPR reduction is performed through the selection of $\kappa$, while security is still enabled by $c_2$. Therefore, the selected $\kappa$ value can be conveyed to the receiver without revealing the security-critical parameter $c_2$. By decoupling the roles of the waveform parameters for PAPR reduction and security, the proposed structure enables PAPR reduction while enhancing PLS.

The CCDF of the PAPR for a single AFDM candidate is given by $1-\bigl(1-e^{-\gamma}\bigr)^N$\cite{CCDF_limit}. If the $U$ candidate signals $\mathbf{s}_u$ are mutually independent, the probability that the PAPRs of all candidates exceed a threshold $\gamma$ is the product of their individual CCDFs. Therefore, the theoretical lower bound of the PAPR CCDF is given by
\vspace{-0.1cm}
\begin{equation}
\begin{aligned}
F_{\mathrm{PAPR}_{\mathrm{CSM}}}(\gamma)
&=
\left[1-\bigl(1-e^{-\gamma}\bigr)^N\right]^U.
\end{aligned}
\label{eq:CSM_theoretical_lower_bound}
\end{equation}
\vspace{-0.1cm}
This corresponds to the ideal case in which the $U$ candidate signals are mutually independent and serves as the theoretical lower bound for CSM \cite{CSM}.

\vspace{-0.2cm}
\subsection{Computational Complexity}
Since $c_2$, $b$, and the candidate set $\mathcal{K}$ are known to both the transmitter and receiver in advance, the phase coefficients associated with the proposed phase function can be precomputed and stored. Specifically, we define $g(c_2,m)=\cos\bigl(\pi c_2m^b\big)$, such that $f(c_2,m;\kappa_u)=\kappa_u m^2g(c_2,m)$. Therefore, the nonlinear phase calculation does not introduce additional online computational complexity.

For each candidate, the multiplication $\mathbf{\Lambda}_{\kappa_u}^{\mathrm H}\mathbf{x}$ requires $N$ complex multiplications. Hence, for $U$ candidates, a total of $UN$ complex multiplications are required. Each candidate then undergoes an $N$-point inverse fast Fourier transform (IFFT). Assuming a radix-2 implementation, the $U$ IFFT operations require $\frac{UN}{2}\log_{2}N$ complex multiplications and $UN\log_{2}N$ complex additions. Since the multiplication by $\mathbf{\Lambda}_{c_1}^{\mathrm H}$ does not affect the PAPR, it only needs to be performed once after selecting the candidate with the minimum PAPR, which requires an additional $N$ complex multiplications.

Therefore, the overall computational complexity of the proposed scheme is $C_{\mathrm{mul}}
=
\frac{UN}{2}\log_{2}N+(U+1)N$, complex multiplications and $C_{\mathrm{add}}
=
UN\log_{2}N$ complex additions. Hence, the proposed scheme has the same online computational complexity as conventional CSM \cite{CSM}, while preserving the proposed security-oriented phase structure.

\vspace{-0.3cm}
\section{PAPR-Oriented Candidate Design and Analysis}\label{sec:PAPR Analysis}
In this section, we analyze the correlation between signals generated with different candidate chirp parameter values, referred to as cross-candidate correlation. To approach the theoretical lower bound shown in \eqref{eq:CSM_theoretical_lower_bound}, the candidate signals should be as close to mutually independent as possible, meaning that they should exhibit low cross-candidate dependence. With lower correlation peaks, our technique can achieve an improved PAPR performance compared with the conventional CSM method in \cite{CSM}.

\vspace{-0.2cm}
\subsection{Cross-Candidate Correlation}

In this subsection, we derive a general expression for the cross-correlation between two candidates generated using a general phase function $f(c_2,m;\kappa)$.

The cross-correlation matrix between the $p$th and $q$th candidate signals is defined as $\mathbf{C}_{pq}
    =
    \mathbb{E}\left\{
    \mathbf{s}_{p}\mathbf{s}_{q}^{\mathrm H}
    \right\}.$
The $(n,n')$th element of $\mathbf{C}_{pq}$ is given by
\vspace{-0.1cm}
\begin{equation}
\begin{aligned}
C_{pq}(n,n')
&=
\frac{1}{N}
e^{j2\pi c_1(n^2-n'^2)}
\sum_{m=0}^{N-1}
\sum_{m'=0}^{N-1}
\mathbb{E}\{x_mx_{m'}^*\} \\
&\quad\times
e^{j2\pi\bigl(
f_p(m)
-f_q(m')
+\frac{mn-m'n'}{N}
\bigr)}.
\end{aligned}
\label{eq:general_candidate_correlation}
\end{equation}
\vspace{-0.1cm}

Assuming that the transmitted symbols are independent with unit average power, 
$\mathbb{E}\{x_mx_{m'}^*\}=\delta_{m,m'}$, \eqref{eq:general_candidate_correlation} reduces to
\vspace{-0.1cm}
\begin{equation}
\begin{aligned}
C_{pq}(n,n')
&\!=\!
\frac{1}{N}
e^{j2\pi c_1(n^2\!-n'^2)}
\!\sum_{m=0}^{N-1}
\!e^{j2\pi\bigl(
f_p(m)
-\!f_q(m)
+\frac{(n-n')m}{N}
\bigr)}.
\end{aligned}
\label{eq:candidate_correlation}
\end{equation}
\vspace{-0.1cm}
Since the factor $e^{j2\pi c_1(n^2-n'^2)}$ has unit magnitude, the magnitude of the cross-correlation depends only on the lag
$\tau=n-n'$. Hence, we define $C_{p,q}(\tau)
=
\frac{1}{N}
\sum_{m=0}^{N-1}
e^{j2\pi
\bigl(
f_p(m)-f_q(m)
+\frac{\tau m}{N}
\bigr)}.$
A useful measure of the dependence between two candidates is the maximum cross-correlation magnitude
$\mu_{p,q} \triangleq \max_{0\leq\tau\leq N-1} \left|C_{p,q}(\tau)\right|$. %
A smaller $\mu_{p,q}$ indicates that the correlation is less concentrated 
at any time lag, which is desirable for candidate selection.

\vspace{-0.2cm}
\subsection{Cross-Candidate Correlation Analysis}
For conventional CSM,
$f_p(m)-f_q(m)=(c_{2,p}-c_{2,q})m^2=\Delta c_2 m^2$.
Following the conventional CSM candidate design, we consider a uniformly spaced candidate set with spacing $\frac{d}{2N}$, where $d$ is an integer. Assuming $p>q$ throughout the following analysis, the difference between the $p$th and $q$th candidates can be written as $\Delta c_2=\frac{\xi}{2N}$, where $\xi=|p-q|d$ characterizes the pairwise candidate separation. Conventional CSM exhibits two practical limitations; (i) its PAPR reduction performance degrades when the candidate spacing becomes large, and (ii) the achievable gain tends to saturate as the number of candidates increases. We analyze the underlying reasons for these limitations through the following proposition.

\begin{proposition}
For uniformly spaced conventional CSM candidates with $\Delta c_2=\frac{\xi}{2N}$, let $\alpha=\gcd(\xi,2N)$ and $h=\frac{2N}{\alpha}$.
When $h$ divides $N$, the cross-candidate correlation exhibits
structured coherent accumulation at the time lags $\tau=k\xi$,
where $k$ is an integer such that $\tau\in[0,N-1]$.
\end{proposition}

\begin{proof}
We focus on the cases $\tau=k\xi$ where $k$ is an integer such that $\tau\in[0,N-1]$. For conventional CSM, the cross-candidate correlation is given by 
\vspace{-0.1cm}
\begin{equation}
C_{p,q}^{\mathrm{conv}}(k\xi)
=
\frac{1}{N}
\sum_{m=0}^{N-1}
e^{j2\pi
(\frac{\xi}{2N}m^2+\frac{k\xi}{N}m)}.
\label{eq:C_CSM_zero}
\end{equation}
\vspace{-0.1cm}
Let $\alpha=\gcd(\xi,2N)$, $
h=\frac{2N}{\alpha}$ and
$f=\frac{\xi}{\alpha}$
, then $\frac{\xi}{2N}={f}/{h},
\qquad
\gcd(f,h)=1.$
Hence, \eqref{eq:C_CSM_zero} can be rewritten as
\vspace{-0.1cm}
\begin{equation}
C_{p,q}^{\mathrm{conv}}(k\xi)
=
\frac{1}{N}
\sum_{m=0}^{N-1}
e^{j2\pi(\frac{f}{h}m^2+\frac{2fk}{h}m)}.
\label{eq:C_CSM_fh}
\end{equation}
\vspace{-0.1cm}
Since $h$ divides $N$, we write
$m=rh+i$, with $r=0,\ldots,K-1$ and $i=0,\ldots,h-1$,
where $K=\frac{N}{h}$. Substituting this into \eqref{eq:C_CSM_fh} yields
\vspace{-0.1cm}
\begin{equation}
C_{p,q}^{\mathrm{conv}}(k\xi)
=
\frac{1}{N}
\sum_{r=0}^{K-1}
\sum_{i=0}^{h-1}
e^{j2\pi
(\frac{f}{h}
(rh+i)^2+\frac{2fk}{h}(rh+i))}.
\end{equation}
\vspace{-0.1cm}
Thus, every block has the same quadratic exponential sum,
\vspace{-0.1cm}
\begin{equation}
G_r
=
\sum_{i=0}^{h-1}
e^{j2\pi
(\frac{f}{h}i^2+\frac{2fk}{h}i)}
=
G_0,
\qquad
\forall r.
\label{eq:Gr}
\end{equation}
\vspace{-0.1cm}
Consequently,
$C_{p,q}^{\mathrm{conv}}(k\xi) = \frac{1}{N} \sum_{r=0}^{K-1}G_r = \frac{K}{N}G_0$. %
Since all $K$ blocks are identical, they add coherently, i.e.,
$\left| \sum_{r=0}^{K-1}G_r \right| \!=\! K|G_0|$. %
Hence, the $k\xi$-lag correlation of conventional CSM contains a structured coherent accumulation.
\end{proof}
The coherent addition of identical block sums can produce large cross-candidate correlation peaks, as demonstrated in Section~V.
In contrast, for our proposed nonlinear phase-function-based selection, the phase difference between the $p$th and $q$th candidates is given by $f_p(m)-f_q(m)
=
\Delta\kappa\,m^2\cos(\pi c_2m^b)$,
where $\Delta\kappa=\kappa_p-\kappa_q$. For a fair comparison,
we adopt the same uniformly spaced candidate structure for $\kappa$,
such that $\Delta\kappa=\frac{\xi}{2N}.$
The corresponding cross-candidate correlation is therefore obtained as
\vspace{-0.1cm}
\begin{equation}
C^{\rm prop}_{p,q}(\tau)
=
\frac{1}{N}
\sum_{m=0}^{N-1}
e^{j2\pi
\left[
\frac{\xi}{2N}m^2\cos(\pi c_2 m^b)
+
\frac{\tau}{N}m
\right]}.
\label{eq:C_prop}
\end{equation}
\vspace{-0.1cm}
For $\tau=k\xi$ where $k$ is an integer such that $\tau\in[0,N-1]$, this reduces to
\vspace{-0.1cm}
\begin{equation}
C^{\rm prop}_{p,q}(k\xi)
=
\frac{1}{N}
\sum_{m=0}^{N-1}
e^{j2\pi
\left[
\frac{\xi}{2N}
m^2\cos(\pi c_2 m^b)+\frac{k\xi}{N}m\right]}.
\label{eq:C_prop_zero}
\end{equation}
\vspace{-0.1cm}
Let $\alpha=\gcd(\xi,2N)$, $h=\frac{2N}{\alpha}$ and $f=\frac{\xi}{\alpha}$, then $\frac{\xi}{2N}=\frac{f}{h}$ and $\gcd(f,h)=1$. Under the same assumption that $h$ divides $N$, using the decomposition $m=rh+i$, \eqref{eq:C_prop_zero} can be expressed as $C^{\rm prop}_{p,q}(k\xi)
=
\frac{1}{N}
\sum_{r=0}^{K-1}
\sum_{i=0}^{h-1}
e^{j2\pi\left[
\frac{f}{h}
(rh+i)^2
\cos\bigl(\pi c_2(rh+i)^b\bigr)+\frac{2fk}{h}(rh+i)\right]}.$
Following a similar approach to the proof of Proposition~1, we define the $r$th block sum following the form in \eqref{eq:Gr}: $G_r^{\rm prop}
=
\sum_{i=0}^{h-1}
e^{j2\pi\left[
\frac{f}{h}
(rh+i)^2
\cos\bigl(\pi c_2(rh+i)^b\bigr)
+\frac{2fk}{h}i
\right]}$.
Unlike conventional CSM, the nonlinear factor
$\cos\bigl(\pi c_2(rh+i)^b\bigr)$ depends explicitly on the block index $r$. Therefore, in general, $G_r^{\mathrm{prop}}\neq G_0^{\mathrm{prop}}, \forall r\neq 0$. Hence, the identical-block property that leads to coherent accumulation in conventional CSM no longer holds for the proposed structure. This breaks the deterministic coherent-addition mechanism responsible for the pronounced correlation peak in conventional CSM, thereby alleviating the two limitations. The resulting cross-candidate correlation over all time lags is further evaluated numerically in Section~\ref{sec:Numerical_Results}.

\vspace{-0.3cm}

\section{Numerical results}\label{sec:Numerical_Results}
In this section, we numerically evaluate the performance of our proposed phase function design in terms of both PLS and PAPR reduction. For BER evaluation, we adopt a four-tap Rayleigh fading channel obtained by interpolating the TDL-C power-delay profile with a nominal delay spread of $300\,\mathrm{ns}$. Each tap follows a Jakes fading model. With a carrier frequency of $30~\mathrm{GHz}$ and a bandwidth of 1.35~MHz, the maximum normalized Doppler shift is $\nu_{\max}=2$. For data detection, an MMSE equalizer is employed at the receiver. Unless otherwise stated, we set $N=64$, $c_1=\frac{2\nu_{\max}+1}{2N}$, and employ quadrature phase shift keying (QPSK) modulation. The candidate set is defined as $\mathcal{K}
    =
    \left\{
    \frac{d}{2N},
    \frac{2d}{2N},
    \ldots,
    \frac{Ud}{2N}
    \right\}$,
where $U$ denotes the number of candidates and $d$ controls the candidate spacing. The simulation results are obtained from $10^7$ Monte Carlo realizations.

\begin{figure}[!t]
    \centering
    \vspace{-0.3cm}
    \subfloat[BER performance under the finite-grid ML attack.\label{fig:PLS}]{%
        \includegraphics[width=0.48\linewidth]{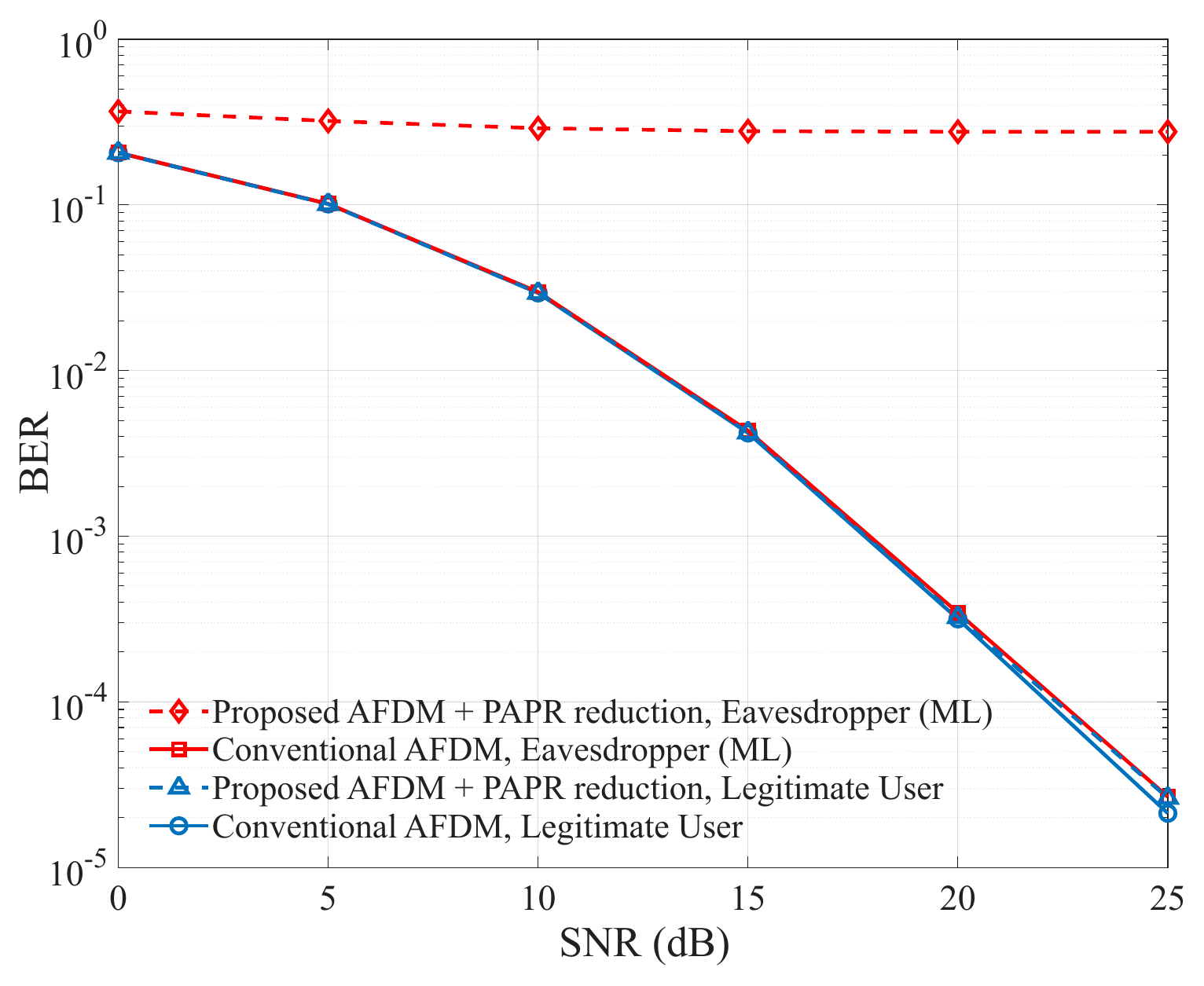}}
    \hfill
    \subfloat[PAPR CCDF performance for $U=6$ and $d=1$.\label{fig:PAPR}]{%
        \includegraphics[width=0.48\linewidth]{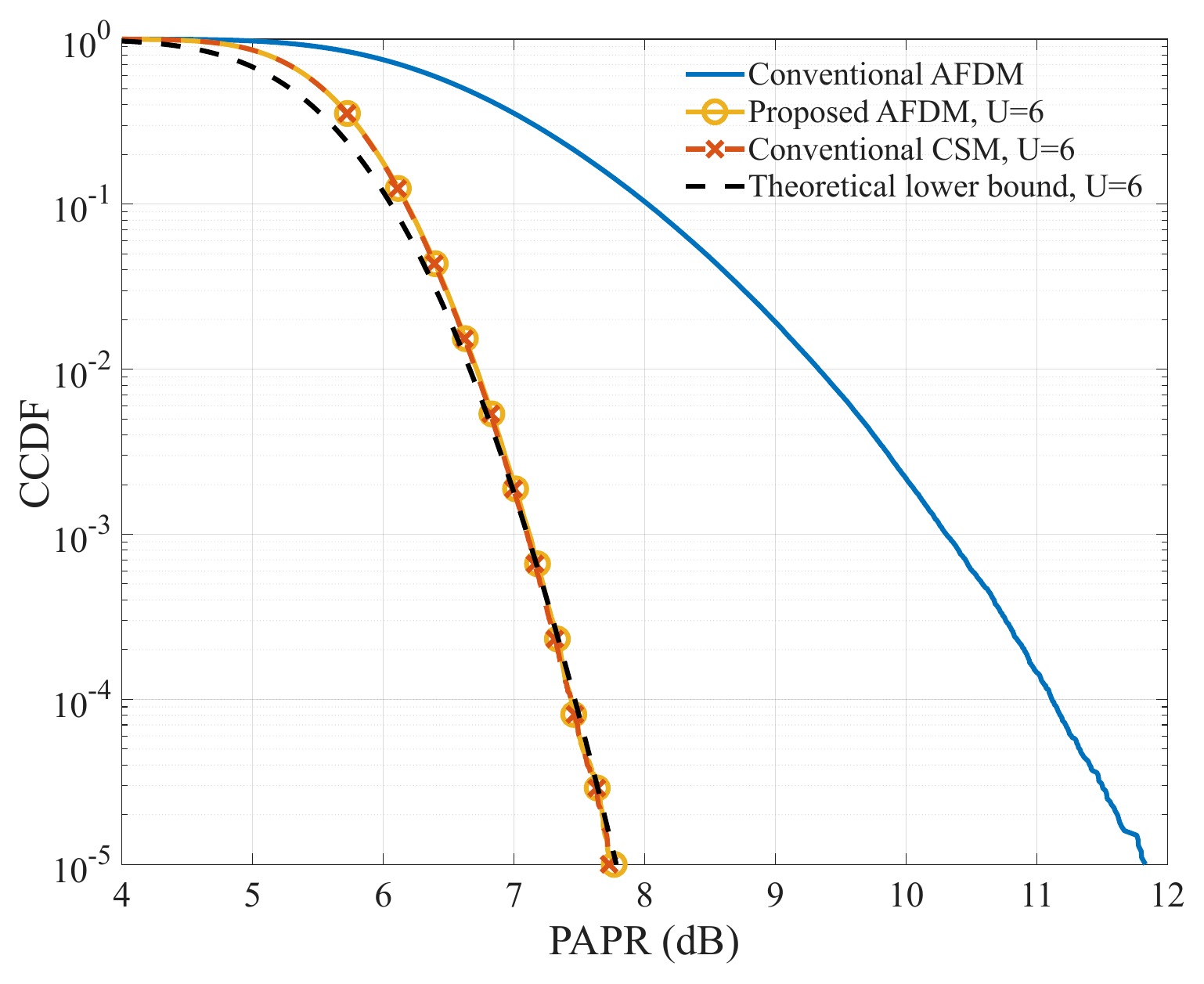}}

    \caption{Joint PLS and PAPR performance of the proposed AFDM structure.}
    \label{fig:PLS+PAPR}

\vspace{-0.2cm}
\end{figure}

We first evaluate the joint PLS and PAPR performance of our technique. We set $b=2$, $c_2=\sqrt{2}-1$, $U=6$ and $d=1$, such that the proposed phase function becomes $f(c_2,m)
    =
    \kappa m^2
    \cos\bigl(\pi(\sqrt{2}-1)m^2\bigr)$.
To evaluate the security performance, we consider the worst-case scenario where the eavesdropper has perfect CSI and knowledge of all waveform parameters except $c_2$, including the selected $\kappa$. An exhaustive finite-grid maximum likelihood (ML) search is performed over $c_2\in(0,1]$ with a step size of $10^{-5}$. For a fair comparison, $c_2=\sqrt{2}-1$ is used for both conventional and proposed AFDM. The resulting BER and PAPR performance are shown in Figs.~\ref{fig:PLS} and \ref{fig:PAPR}, respectively.

As shown in Fig.~\ref{fig:PLS}, the eavesdropper can successfully recover the conventional AFDM signal using the ML-estimated $c_2$, as its BER closely follows that of the legitimate user. In contrast, the proposed AFDM waveform exhibits a pronounced BER floor at the eavesdropper, while the BER of the legitimate user remains essentially unchanged. This demonstrates that the proposed PAPR-selection mechanism preserves the security advantage provided by the nonlinear phase-function design. Meanwhile, Fig.~\ref{fig:PAPR} shows that the proposed scheme achieves approximately $4$~dB PAPR reduction compared with conventional AFDM at a CCDF of $10^{-4}$. Moreover, its PAPR performance closely approaches the theoretical lower bound and is comparable to that of conventional CSM. These results demonstrate that the proposed structure can simultaneously enhance resistance against parameter-estimation attacks and achieve effective PAPR reduction.

\begin{figure}[!t]
    \centering
    \begin{minipage}[t]{0.48\linewidth}
        \vspace{0pt}
        \centering
        \includegraphics[width=\linewidth]{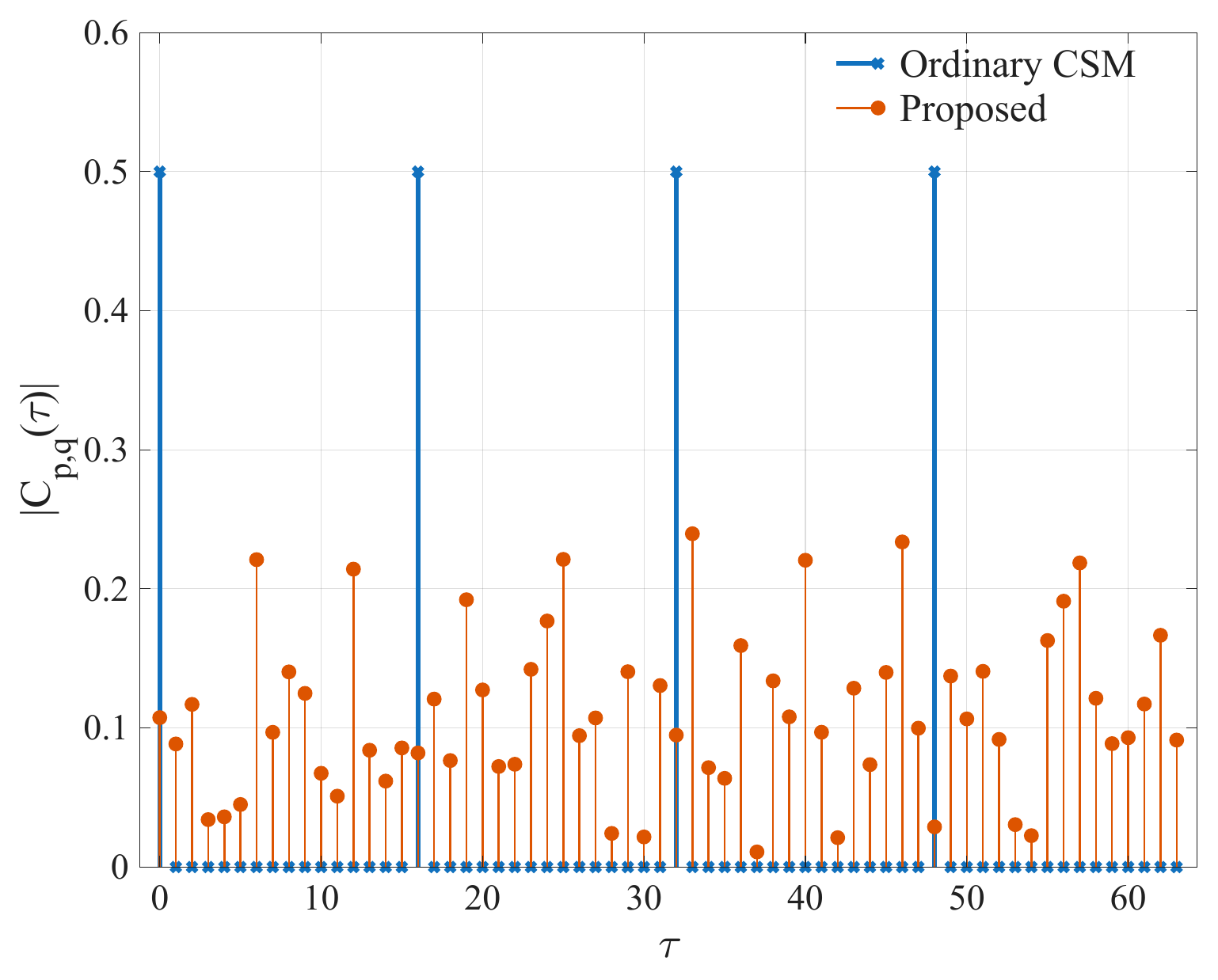}
        \caption{Cross-candidate correlation magnitude over all time lags for $\xi=16$.}
        \label{fig:cross-correlation}
    \end{minipage}\hfill
    \begin{minipage}[t]{0.48\linewidth}
        \vspace{0pt}
        \centering
        \tablecaption{Worst-case cross-candidate correlation for different values of $\xi$.}
        \label{tab:correlation}
\begin{tabular}{c|cc}
\hline
$\xi$ & $|\mu^{\rm conv}_{p,q}|$ & $|\mu^{\rm prop}_{p,q}|$ \\
\hline
1  & 0.1250 & 0.2803 \\
2  & 0.1768 & 0.2597 \\
4  & 0.2500 & 0.2689 \\
8  & 0.3536 & 0.2508 \\
16 & 0.5000 & 0.2397 \\
32 & 0.7071 & 0.2942 \\
\hline
\end{tabular}
    \end{minipage}
\vspace{-0.2cm}
\end{figure}

Table \ref{tab:correlation} summarizes the maximum cross-correlation magnitudes for the tested values of $\xi$. The proposed scheme maintains values between approximately $0.23$ and $0.30$, whereas conventional CSM reaches $0.7071$ at $\xi\!=\!32$. For $\xi\!=\!16$, Fig.~\ref{fig:cross-correlation} shows that conventional CSM exhibits pronounced peaks at $\tau=k\xi$ which is consistent with our results in Section~IV. In contrast, our proposed scheme suppresses the peaks and more evenly distributes the correlation across time lags.

\begin{figure}[!t]
    \centering
    \begin{minipage}[t]{0.48\linewidth}
        \centering
        \includegraphics[width=\linewidth]{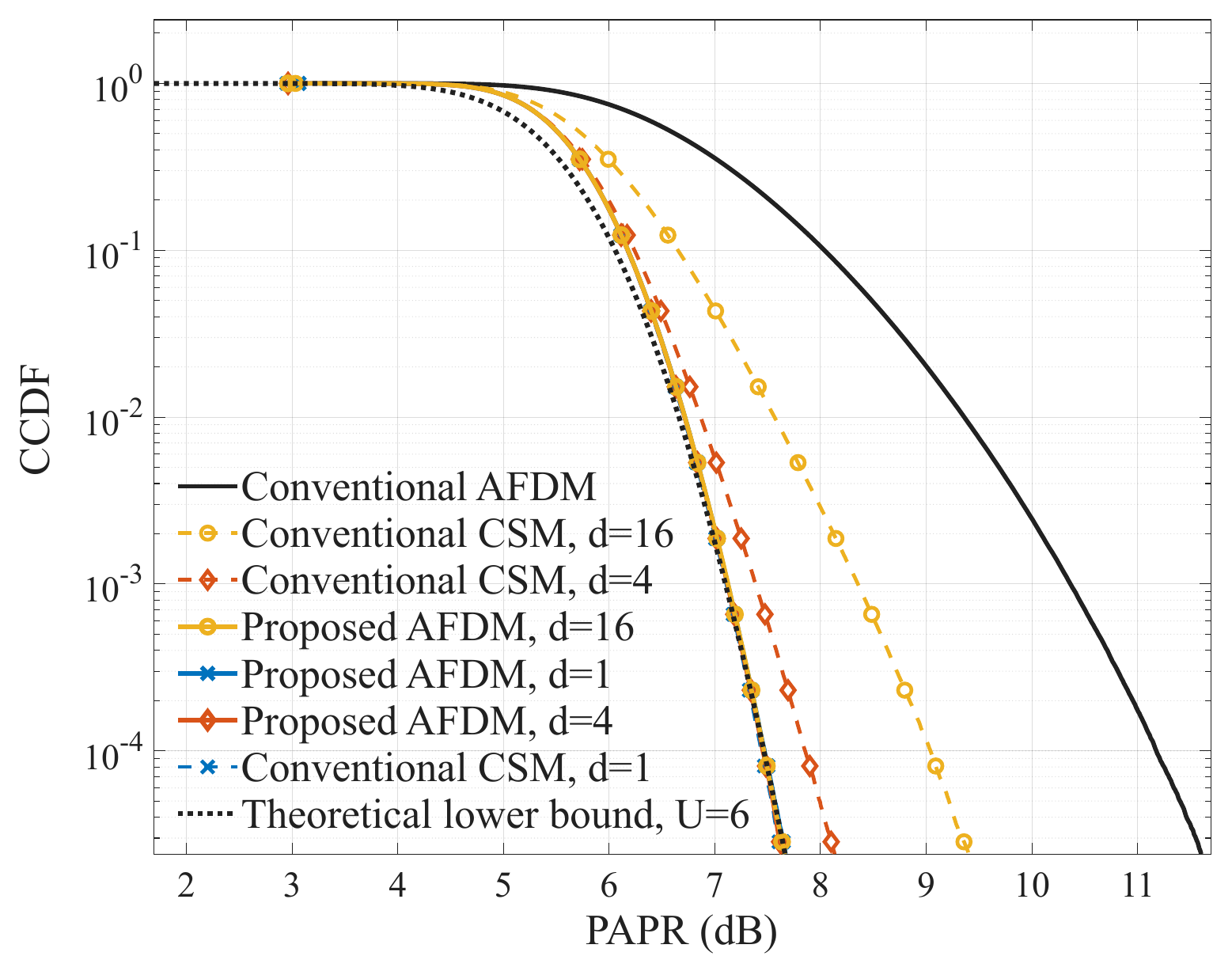}
        \caption{PAPR performance of conventional CSM and the proposed method for different values of $d$ with $U=6$.}
        \label{fig:papr_d}
    \end{minipage}\hfill
    \begin{minipage}[t]{0.48\linewidth}
        \centering
        \includegraphics[width=\linewidth]{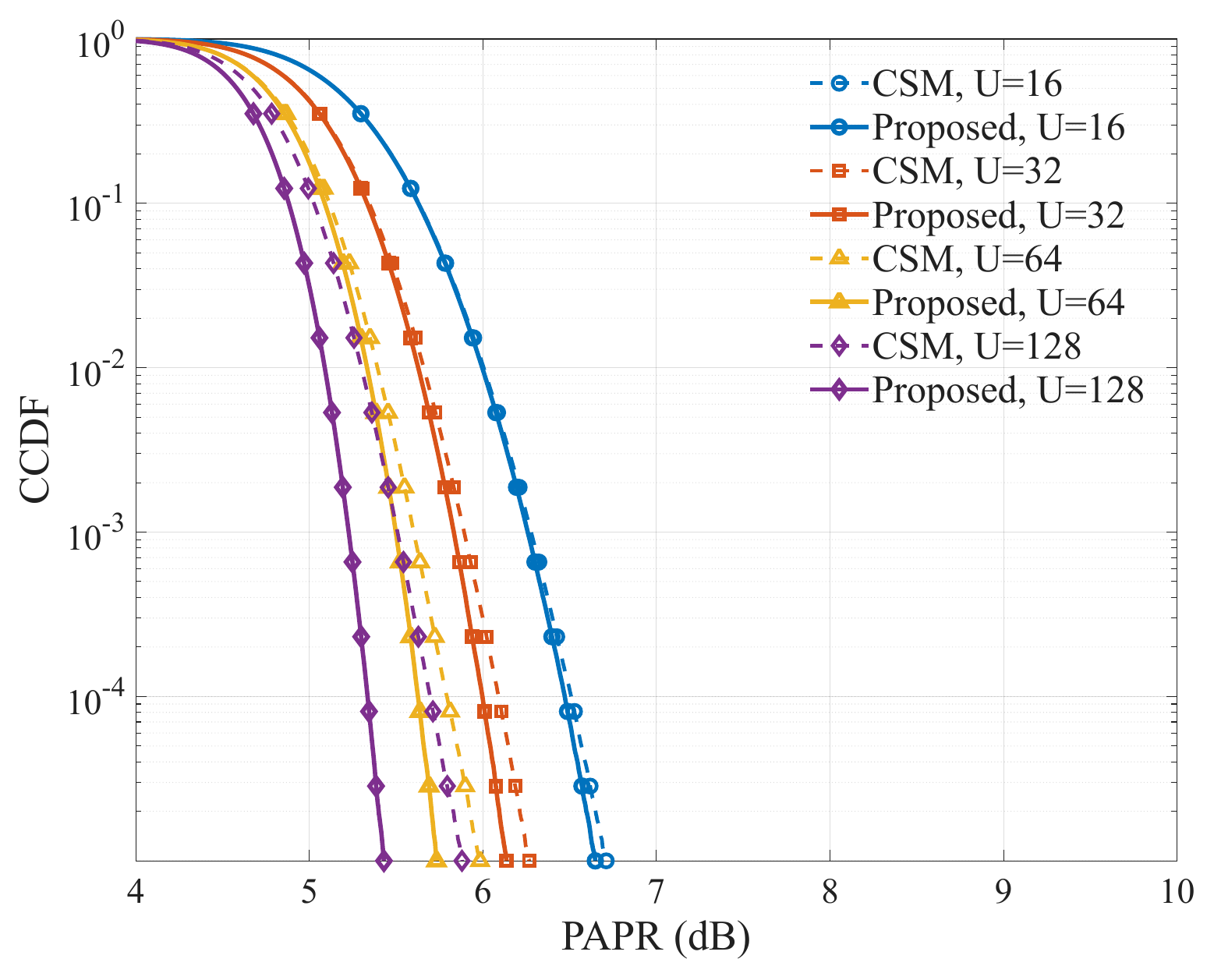}
        \caption{PAPR performance of conventional CSM and the proposed method for different candidate-set sizes $U$ with $d=1$.}
        \label{fig:papr_U}
    \end{minipage}

\vspace{-0.2cm}
\end{figure}

We fix $U=6$ and consider $d=\{1,4,16\}$. As shown in Fig.~\ref{fig:papr_d}, as $d$ increases, the performance of our proposed scheme remains close to the theoretical lower bound, while that of the conventional CSM degrades significantly. This further validates our cross-candidate correlation analysis in Section~\ref{sec:PAPR Analysis}.

We next investigate the impact of the candidate-set size $U$ on the PAPR reduction performance by fixing $d=1$ and varying $U=\{16,32,64,128\}$. The corresponding PAPR CCDFs are shown in Fig.~\ref{fig:papr_U}. As $U$ increases, both conventional CSM and the proposed scheme achieve lower PAPR due to the increased number of candidate signals available for selection. For $U=16$, the two schemes exhibit comparable PAPR performance. However, as $U$ increases, the performance gap gradually becomes more pronounced. In particular, conventional CSM exhibits diminishing PAPR-reduction gains for large $U$, whereas the proposed structure continues to benefit from the increased candidate-set size. This behavior is consistent with the cross-candidate correlation analysis, since the larger worst-case correlation among conventional CSM candidates limits the effective diversity of the candidate set, while the proposed structure suppresses these pronounced correlation peaks and maintains lower cross-candidate dependence. Therefore, the proposed structure is better suited to large candidate-set sizes than conventional CSM.

\vspace{-0.2cm}

\section{Conclusion}
In this letter, we proposed a new nonlinear phase structure for $c_2$ that can simultaneously provides PLS and effectively reduce PAPR. Correlation analysis and simulations showed that the design suppresses pronounced cross-candidate correlation peaks and enables more effective use of larger candidate sets than conventional CSM technique. Our numerical results demonstrated resilience to the evaluated finite-grid exhaustive-search attacks and PAPR performance close to the theoretical lower bound.

\vspace{-0.2cm}
\bibliographystyle{IEEEtran}
\bibliography{biblio}

\end{document}